\documentclass[sigconf,nonacm]{acmart}

\setcopyright{none}
\renewcommand\footnotetextcopyrightpermission[1]{}
\acmConference[SenSys '27]{The 25th ACM Conference on Embedded Networked Sensor Systems}{May 17–20, 2027}{Boulder, CO, USA}
\acmYear{2027}
\acmDOI{}
\acmISBN{}

\usepackage{tabularx}
\usepackage{booktabs}
\usepackage{array}

\usepackage{multirow}
\usepackage{xspace}
\usepackage{enumitem}
\usepackage{subcaption}
\usepackage{tikz}
\usetikzlibrary{positioning,arrows.meta,fit,backgrounds}
\usepackage[normalem]{ulem}

\newcommand{\sysname}{\textsc{OpenHIPE}\xspace}
\newcommand{\sfz}{\textsf{SFZ}\xspace}
\newcommand{\para}[1]{\noindent\textbf{#1}}
\newcommand{\1}{{\em (i)}}
\newcommand{\2}{{\em (ii)}}
\newcommand{\3}{{\em (iii)}}

\newcommand{\eg}{\emph{e.g.},\xspace}

\usepackage[table]{xcolor}

\definecolor{best}{RGB}{198,239,206}      \definecolor{second}{RGB}{230,230,230}

\newif\ifshowcomments
\showcommentsfalse
\ifshowcomments
  \newcommand{\tian}[1]{{\color{orange}(Tian: #1)}}
  \newcommand{\yiqin}[1]{{\color{purple}(Yiqin: #1)}}
  \newcommand{\tbd}[1]{{\color{red}\textbf{[TBD:~#1]}}}
\else
  \newcommand{\tian}[1]{}
  \newcommand{\yiqin}[1]{}
  \newcommand{\tbd}[1]{}
\fi

\newcommand{\emul}[1]{\emph{\uline{#1}}}

\begin{document}

\title{\sysname: An Open-Source Software Ecosystem for Human-Centered Evaluation of Interactive Perception Systems}

\author{Harsh~Chhajed$^{2*}$, Michael~Eaton$^{1*}$, Ashkan~Ganj$^{2*}$, Zhanhong~Huang$^{2*}$, Chenxi~Ji$^{3*}$,\\
Yige~Lu$^{1*}$, Christian~Palladino$^{1*}$, Piyush~Satish~Patankar$^{1*}$, Harsh~Shah$^{2*}$, Tamanna~Taneja$^{1*}$,\\
Ruolin~Ye$^{3*}$, Xilin~Zhu$^{1*}$, Lirong~Xiang$^{3}$, Tian~Guo$^{2\dagger}$, Yiqin~Zhao$^{1\dagger}$}
\affiliation{\institution{$^{1}$Rochester Institute of Technology, Rochester, NY, USA \quad $^{2}$Worcester Polytechnic Institute, Worcester, MA, USA \quad $^{3}$Cornell University, Ithaca, NY, USA}
  \country{}}

\renewcommand{\shortauthors}{Chhajed et al.}

\begin{abstract}
New generations of intelligent systems, including extended reality (XR) and robotics, are rapidly emerging with the potential to transform many aspects of daily life.
% Powered by advanced perception models, these systems can leverage device mobility to interactively perceive their surroundings and continuously adapt to changing environments.
% In doing so, they often operate in a closed loop with human users.
% The complex interactions among perception models, devices, dynamic environments, and users shape these systems' performance over time.
% As interactive perception systems move into real-world use, the need for rigorous evaluation becomes increasingly urgent.
This paper presents \sysname, an open-source ecosystem for human-centered interactive perception system evaluation.
\sysname provides systematic methods and toolkits that bridge traditionally separate research communities, including immersive, robotic, and mobile systems, to conduct human-centered evaluation tasks.
Specifically, \sysname includes a cross-platform software stack for multimodal sensor data processing pipelines that enable high-performance sensor data capture and reproducible simulation.
\sysname also supports community-driven evaluation with direct integration with existing tools and easy-to-use interactive online infrastructure for conducting, comparing, and disseminating human-centered evaluations and results.
Finally, we showcase the utility of \sysname through an XR-based human perceptual quality evaluation study and a robotic teleoperation reproducibility study.
\end{abstract}




\maketitle

\makeatletter
\if@ACM@anonymous\else
  {\renewcommand\thefootnote{}\footnotetext{$^{*}$Student authors are listed alphabetically by last name. $^{\dagger}$Corresponding authors: \nolinkurl{yzigm@rit.edu}, \nolinkurl{tian@wpi.edu}.}}
\fi
\makeatother

\section{Introduction}
\label{sec:intro}

Advances in machine perception have produced a growing class of computing platforms that sense, reason about, and act within the physical world alongside human users. Augmented reality (AR) headsets help warehouse workers coordinate with intelligent machines while keeping track of task-relevant objects~\cite{fronk2026artoo}. Body-tracked virtual reality (VR) devices guide patients through measurable rehabilitation exercises~\cite{eom2026rhythms}. Robots learn manipulation skills from human demonstrations~\cite{wang2023mimicplay,mandlekar2020gti}. In each case, perception and action are coupled as device and user motion determine what the sensors observe, and the perception output in turn shapes what the user sees and does next~\cite{bohg2017interactive,xiong2025vision}. We refer to these systems as \emph{interactive perception systems}.

Within this interactive perception loop, these systems often operate in a closed loop with user and environmental actors. Thus, their quality cannot be established by algorithm-centric benchmarks alone~\cite{arcade2026,Giroux2024Other,Olsen2007EvaluatingUISystems,BansalEtAl2021WholeParts}. A depth estimator with a better mean absolute error does not necessarily produce more convincing occlusions in AR, and a lighting estimator that wins on a static test set may flicker when the camera moves~\cite{arcade2026}. Tracking errors that are negligible individually may accumulate and drastically impact how a teleoperator moves the robot. Evaluating such systems requires measuring how perception errors propagate through the device, the application, and finally the human~\cite{BucincaEtAl2021TrustThink,SteinfeldEtAl2006CommonMetrics}.
Unfortunately, very few works have established a rigorous evaluation of the interactive perception system stack beyond the numerical benchmarks~\cite{ganj2023expar}.

\begin{figure*}[t]
  \centering
\includegraphics[width=\linewidth]{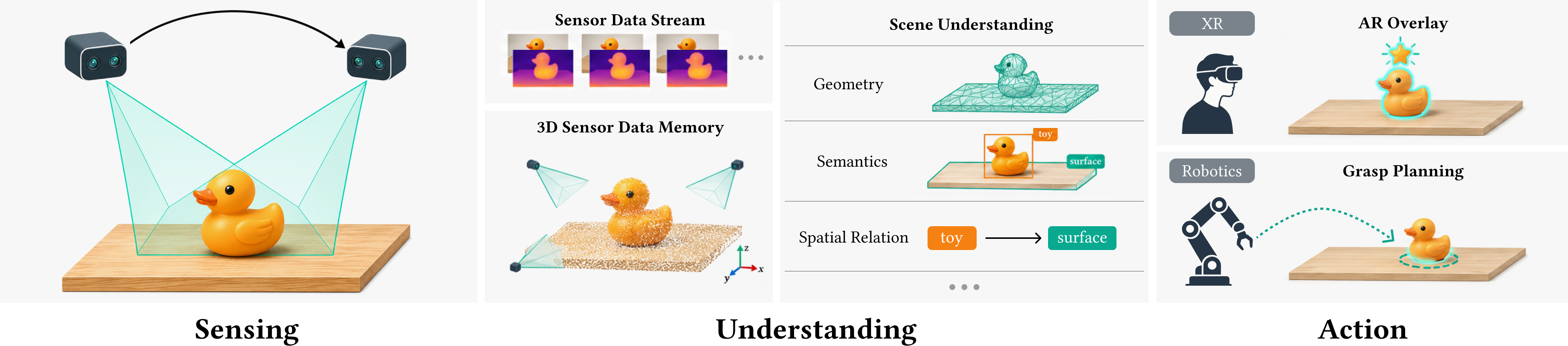}
  \vspace{-2em}
  \caption{Sensing-understanding-action paradigm.
    We summarize the interactive perception workflow as a sensing-understanding-action paradigm. This workflow enables context-aware actions, such as AR overlays in XR and grasp planning in robotics.
}
  \label{fig:interactive_perception_workflow}
  \Description{A layered diagram with Capture at the bottom, Evaluate and Share in the middle, and XR and robotics applications on top.}
\end{figure*}

To lower the barrier for interdisciplinary researchers to engage in rigorous evaluation practices, we design, implement, and maintain \sysname, an open-source software ecosystem for \underline{H}uman-centered \underline{I}nteractive \underline{P}erception system \underline{E}valuation.
This paper describes key components of \sysname for addressing real-time data capturing, reproducible experiments, and community-driven evaluation, our experience using \sysname to evaluate an XR-based and a robotic interactive perception system, and lessons learned.

\sysname provides cross-platform, easy-to-use tools to capture multiple sensor streams, e.g., camera images, depth, and device poses, and preserves their temporal relationships, an important element required by the interactive perception systems evaluation.
\sysname introduces \emul{spatiotemporal slices}, a new data type that preserves sensor and contextual information for important evaluation tasks. While capturing, existing practices often rely on device- or vendor-specific tools~\cite{arcore_recording,reality_composer,bukhari2026evaluatar} that create gaps across evaluation datasets and results. \sysname simplifies this process by providing cross-platform sensor recording toolkits and an open sensor data format, SFZ. Together with a Python SDK, these tools allow researchers to capture synchronized sensor data and reuse the recordings across different evaluation workflows.

Moreover, \sysname supports reproducible experiments by connecting recorded sensor data to rendering and simulation environments. Existing evaluations often involve a user interacting with a device and its physical surroundings. However, replicating user behavior, e.g., walking trajectories and device movements, is difficult~\cite{CockburnEtAl2020Replication,MunafoEtAl2017Manifesto}. As a result, comparing systems in separate experiment runs can introduce input variations that obscure their performance differences. \sysname provides a Unity-based data player that replays recorded sensor streams and integrates them into application workflows. For example, researchers can evaluate different depth estimators using the same camera observations and device poses, and compare the resulting AR occlusions.

Lastly, \sysname provides online evaluation tools and a platform for sharing results to support community-driven evaluation. Today, evaluating interactive perception systems remains challenging because understanding their real-world performance requires testing across diverse users, devices, and physical environments. This breadth is often difficult for individual research groups to cover.
\sysname directly integrates existing evaluation tools to support today's and future human-centered interactive perception tasks. The generated datasets, benchmarks, and results can be shared through \sysname's online platform. With the online community infrastructure, researchers can collectively explore system limitations under a broader range of real-world conditions and accelerate project adoption across communities.

We demonstrate \sysname through two use cases. The first is a game-based perceptual study in which participants identify virtual objects placed in a physical room under different lighting estimation conditions, and we use detection time, discovery order, and gaze data to examine how estimated lighting affects the visibility and perceived realism of virtual content.
The second uses a robotic platform~\cite{Chhajed2026Other} to reproduce device trajectories recorded from human motion, allowing different perception models to run with live sensors under repeatable physical movement.

Together, these use cases illustrate how \sysname supports both studies
of human responses to perception outputs and controlled comparisons
under representative device motion.
We further justify \sysname's design through the evaluation of core system performance
on commodity XR devices.
In particular, under default settings, \sysname reduces color image storage by 199x with minimal data fidelity loss.

In summary, this paper makes the following contributions:
\begin{itemize}[leftmargin=*,topsep=2pt,itemsep=1pt]
  \item We present \sysname, an open-source software ecosystem for human-centered interactive perception system evaluation. \sysname provides a hardware-accelerated cross-platform recorder, application-transparent replay, the \sfz open session format, and a Python SDK with a dataset loader and utility tools.
  \item We demonstrate \sysname through two case studies: a game-based evaluation of lighting realism using detection behavior and gaze, and a repeatable closed-loop evaluation using robotic reproduction of human motion.
  \item We justify the design of the \sysname capture pipeline through the evaluation on three commodity devices. \sysname reduces end-to-end latency by up to 98\% compared to baseline methods, and reduces color storage by 199x through hardware video encoding and asynchronous I/O designs.
\end{itemize}

 \section{Evaluating Interactive Perception Systems}
\label{sec:background}

To understand the current challenges and practical limitations of evaluating interactive perception systems, we first describe a unified \emph{sensing-understanding-action paradigm} for interactive perception workflows.
We then pinpoint the challenges and gaps in existing evaluation practices via representative work across AR, VR, and robotics~\cite{huzaifa2021illixr,zhao2024arflow,arcore,hu2025xr,rosbag2,mandlekar2022robomimic,li2025simpler,tao2025maniskill3,nasiriany2026robocasa365}.

\begin{table*}[t]
\centering
\caption{A comparison of recent frameworks and their support for
interactive perception evaluation, from recording real-device sensor data
and contextual information to replaying recordings within applications
and simulators. In this table, we compare common evaluation tasks across the tested frameworks.
Context capture is either provided natively (Native) or
requires user-defined instrumentation (Custom). Recorded replay supports
sensor or message streams (Y), simulation states or actions (S), physical motion (P), or visualization only (V). Experiment integration is assessed within each
framework's supported environments. QoE refers to objective
quality-of-experience metrics, and an em dash indicates that support
was not established in the reviewed sources.}
\label{tab:characterization}
\begingroup
\Small
\setlength{\tabcolsep}{3pt}
\renewcommand{\arraystretch}{1.15}
\newcommand{\theadcell}[1]{\multicolumn{1}{c}{$\vcenter{\hbox{\shortstack[c]{#1}}}$}}
\begin{tabularx}{\textwidth}{
  @{}l c
  >{\raggedright\arraybackslash}p{3.5cm}
  c c c
  >{\centering\arraybackslash}X
  >{\centering\arraybackslash}X
  >{\centering\arraybackslash}X@{}
}
\toprule
\theadcell{Framework}
 & \theadcell{Domain}
 & \theadcell{Evaluation scope}
 & \theadcell{Sensor\\recording}
 & \theadcell{Context\\capture}
 & \theadcell{Recorded\\replay}
 & \theadcell{Controlled\\factors}
 & \theadcell{Experiment\\integration}
 & \theadcell{Human\\evaluation} \\
\midrule
ILLIXR~\cite{huzaifa2021illixr}
 & XR & End-to-end XR systems
 & Y & --- & Y
 & Components & Built-in & QoE metrics \\

ARFlow~\cite{zhao2024arflow}
 & XR & Capture and visualization
 & Y & Custom & V
 & --- & Manual & --- \\

ARCore~\cite{arcore_recording}
 & XR & AR session replay
 & Y & Custom & Y
 & --- & Built-in & --- \\

XR Reality Check~\cite{hu2025xr}
 & XR & Cross-device tracking
 & Y & --- & ---
 & Motion & --- & --- \\

ARBot~\cite{Chhajed2026Other}
 & XR & Repeatable physical motion
 & Y & Native & P
 & Motion & Built-in & User studies \\

ARCADE~\cite{arcade2026}
 & XR & Human-centered CV eval.
 & Y & Native & Y
 & Model, task & Built-in & User studies \\

CoMIC~\cite{9903382}
 & XR & Multi-user XR systems
 & Y & Native & ---
 & Network, users & Proposed & QoE metrics \\

ROS 2 rosbag2~\cite{rosbag2}
 & Robotics & Message recording and replay
 & Y & Custom & Y
 & Replay rate & Built-in & --- \\

robomimic~\cite{mandlekar2022robomimic}
 & Robotics & Learning from demonstrations
 & --- & Native & S
 & Training & Built-in & --- \\

SIMPLER~\cite{li2025simpler}
 & Robotics & Real-to-sim policy evaluation
 & --- & --- & ---
 & Visual, control & --- & --- \\

ManiSkill3~\cite{tao2025maniskill3}
 & Robotics & Parallel simulation
 & --- & Native & S
 & Scene, camera & Built-in & --- \\

RoboCasa365~\cite{nasiriany2026robocasa365}
 & Robotics & Generalist policy benchmarks
 & --- & Native & S
 & Scene, task & Built-in & --- \\
\bottomrule
\end{tabularx}
\endgroup
\end{table*}

\subsection{The Interactive Perception Workflow}
\label{sec:interaction_workflow}

Interactive perception systems use observations of the physical world to support actions that influence subsequent observations. This dependency between perception and action is central to many interactive perception workflows~\cite{bohg2017interactive,zhao2022litar,xihe_mobisys2021}. Human users can also participate in this loop: their movements shape sensor inputs, and their responses to system outputs affect subsequent interactions. For example, an AR application uses estimated lighting to render virtual objects as a user moves the device~\cite{zhao2022litar,xihe_mobisys2021}, while a robot uses visual observations to guide manipulation~\cite{Chhajed2026Other}.

Figure~\ref{fig:interactive_perception_workflow} illustrates this workflow through three stages: \emul{sensing}, \emul{understanding}, and \emul{action}. \emph{Sensing} captures observations of the physical environment and user, such as camera images, depth measurements, and inertial signals. \emph{Understanding} processes these observations to estimate information needed by the application, such as device poses, environmental lighting, object locations, and human motion. \emph{Action} uses these estimates to present feedback to a user or control a machine.

Each stage can involve multiple interdependent components. For example, Xihe~\cite{xihe_mobisys2021}, a mobile AR lighting estimation system, uses RGB-D observations and device poses to construct point clouds, estimate environmental lighting, and update virtual object rendering. Tracking and depth information, therefore, support lighting estimation, whose output is consumed by the rendering engine. In robot manipulation, MimicPlay~\cite{wang2023mimicplay} uses visual observations and robot state to generate actions that change the observed scene. Therefore, to comprehensively understand interactive perception system behavior requires examining both individual components and their interactions within the system.

\subsection{Evaluation Challenges}
\label{sec:evaluation_challenges}

Within this shared sensing-understanding-action paradigm, several common evaluation challenges arise across interactive perception systems.
This shared workflow introduces practical challenges for evaluating interactive perception systems. For example, the sensing stage requires data collection to extend beyond task-specific sensor inputs to include multimodal sensor data, environmental changes, and application states. Evaluation must also account for system performance constraints. Conducting such experiments can require integrating heterogeneous devices and software platforms, as well as expertise in sensing, perception, application development, and human studies.

First, \emul{capturing context-rich interactions} requires more than collecting inputs for a single perception task. Interactive perception systems process multimodal sensor data in real time, and their behavior also depends on the environment and the application. For example, evaluating AR lighting estimation requires camera observations and device poses, together with information about the scene and the virtual objects being rendered. These data must be recorded together so that researchers can understand the conditions under which the system operates. However, recording consumes resources that the application also needs. Capturing sufficient information without disrupting the running system is therefore challenging.

Second, \emul{conducting controlled and reproducible comparisons} is difficult because the conditions of an interaction can change between trials. For example, asking a user to repeat a movement does not guarantee the same device trajectory or camera views. Changes in lighting or object positions can also affect the observations. Such differences make it difficult to determine whether an improvement comes from the evaluated method or from more favorable inputs. Replaying recorded data can help control input variation. However, users or robots may respond differently when a method produces different outputs. Evaluation must therefore consider both repeatable inputs and the interactions that follow from system outputs.

Third, \emul{bringing together expertise across research communities} requires substantial coordination. Evaluating these systems involves questions about perception accuracy, system performance, and human experience. Answering them requires expertise from communities such as computer vision, mobile computing, computer graphics, robotics, and HCI. For example, an AR evaluation may involve deploying a perception model, measuring its runtime overhead, and conducting a user study of the rendered results. Researchers must connect these activities to understand how the system performs as a whole. Building the necessary experimental setup can therefore be difficult for a research group with expertise and experience in only part of the workflow.

\begin{figure*}[t]
  \centering
\includegraphics[width=\linewidth]{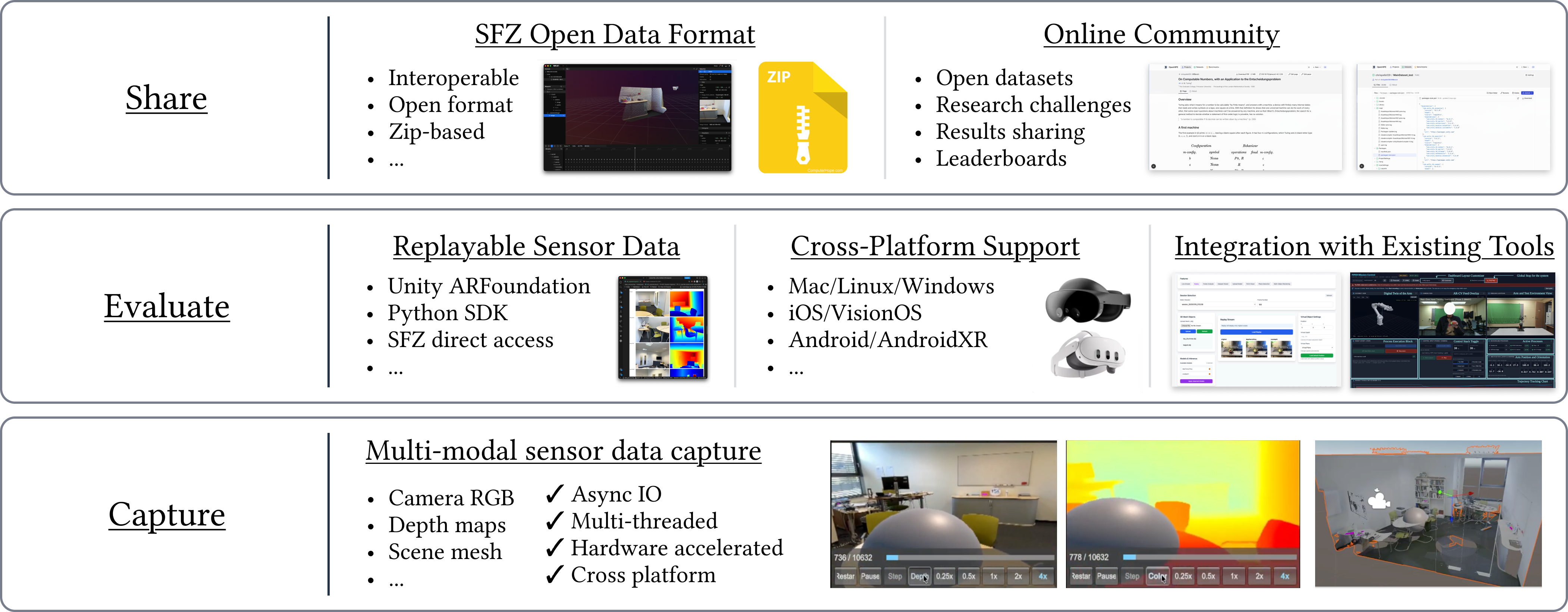}
  \caption{Overview of \sysname.
     \sysname provides an integrated workflow for capturing multimodal sensor data, evaluating interactive perception systems through replayable and cross-platform experimentation, and results sharing.
}
  \label{fig:overview}
  \Description{A layered diagram with Capture at the bottom, Evaluate and Share in the middle, and XR and robotics applications on top.}
\end{figure*}

\subsection{Gaps in Existing Evaluation Tools}
\label{subsec:gaps_in_existing_eval_tools}

To understand how existing work addresses these challenges and where gaps remain, Table~\ref{tab:characterization} summarizes the evaluation practices of representative systems and research platforms across XR and robotics.
Existing tools provide substantial support for individual parts of
the evaluation workflow, but connecting these capabilities remains
difficult.

First, \emul{recorded data and context follow different conventions}.
ARFlow supports streaming and storing AR device data, while Robomimic
organizes observations, actions, and environment metadata for learning
from demonstrations~\cite{zhao2024arflow,mandlekar2022robomimic}.
ManiSkill3 also records information needed to replay the simulated
trajectories~\cite{tao2025maniskill3}.
These representations serve their respective workflows well.
However, moving data between workflows requires matching the recorded
information to the interfaces and assumptions of the receiving tool.
A common file container alone does not establish how scene information,
application states, and observations should be interpreted together.

Second, \emul{evaluation capabilities are tied to different execution
environments}. ILLIXR supports evaluation within an integrated XR
runtime~\cite{huzaifa2021illixr}, while XR Reality Check provides a
physical testbed for comparing device tracking~\cite{hu2025xr}.
SIMPLER instead evaluates robot policies in simulated environments
designed to approximate real-world conditions~\cite{li2025simpler}.
These approaches address complementary questions, but their inputs
and experimental setups are not directly interchangeable.
Researchers must therefore connect the relevant tools when an
evaluation spans recorded observations, application execution,
and physical interaction.

Third, \emul{reusing an evaluation requires more than obtaining its
data}. Recent frameworks have made substantial progress in this direction.
For example, RoboCasa365 provides shared tasks, environments, and
demonstrations for systematic policy evaluation~\cite{nasiriany2026robocasa365}.
Nevertheless, extending an evaluation to another application still
requires compatible software, configuration, assets, and procedures.
ExpAR motivates shared experimental infrastructure~\cite{ganj2023expar},
and recent work on XR benchmarking similarly emphasizes environment
representations, user actions, system conditions, and evaluation
metrics~\cite{popescu2025benchmarking}.
The remaining need is to make these experimental resources easier
to exchange and combine across research workflows.

\section{The \sysname Ecosystem}
\label{sec:design}

\sysname provides software infrastructure to work with a reusable sensor data session that connects three activities: capturing, replaying, and interactive perception experiments.
Figure~\ref{fig:overview} illustrates the software stack of \sysname.
\sysname consists of two main components. \1 SensorFlex and web-based interactive evaluation tools. SensorFlex provides cross-platform sensor recording and replay, using the \sfz open session format to preserve spatiotemporal slices for reuse across experiments. A companion Python SDK and dataset converters connect these recordings to offline analysis and existing datasets. \2 The web-based tools support interactive inspection of perception outputs, human-centered evaluation, and results sharing. \sysname provides direct support for XR and robotics researchers in human-centered evaluation tasks.
Researchers can capture an interaction once, replay its observations through different perception pipelines, and share the session together with evaluation procedures and results.
\sysname supports evaluation integrations for XR and robotics applications.

\para{Generative AI usage disclosure.}
We used Claude Code~\cite{claudecode}, Codex~\cite{codex}, and OpenCode~\cite{opencode} in the development of \sysname's main components. The authors reviewed and revised the generated code and validated its functionality through code review.

\subsection{Overview}
\label{subsec:overview}

\para{Design goals.}
We use the evaluation challenges described in Section~\ref{sec:background} to guide the following three design goals.
(i) \emph{Cross-platform sensor data capture.} \sysname should simplify capturing multimodal sensor data across devices and preserve the information needed to interpret the recordings outside the original capture environment.
(ii) \emph{Reproducible evaluation workflows.} \sysname should allow researchers to easily integrate recorded data through existing applications and conduct reproducible evaluations. It should also connect these experiments to perceptual studies and repeatable physical evaluation.
(iii) \emph{Community engagement.} \sysname should allow researchers to share datasets, evaluation code, and results, and build on contributions from others. These resources should support broader evaluation across devices, physical environments, and application tasks.

\para{Key design insight.} To support the complex dynamics in evaluating interactive perception systems, \sysname introduces \emph{spatiotemporal slices}, a novel design that represents a bounded segment of an interaction. Each slice preserves sensor observations together with their timestamps, along with multimodal sensor data frames. These data describe what the device observed and how its viewpoint and observations changed over time. By replaying a slice through different perception pipelines, researchers can compare their application-level effects under consistent recorded inputs. The same slice can also supply observations and scene context to simulation environments or generate stimuli for human-centered studies. This abstraction connects capture, replay, and sharing around a reusable experimental input.

\subsection{Spatialtemporal Slice}
\label{subsec:sfz}

\para{Design concept.}
We define a \emph{spatiotemporal slice} as a recorded segment of an interaction that preserves sensor observations and their spatial and temporal relationships over a bounded period. A slice contains sensor frames together with environmental and application information that describes the context in which the interaction takes place. Sensor samples are recorded with timestamps indicating when they were acquired. These timestamps preserve the temporal relationships among observations, including those from sensors operating at different sampling rates. Contextual information can include the recording date and time, relevant user profile attributes, and the application's task and configuration, such as whether it performs lighting estimation or depth-based occlusion. Beyond individual frames, a slice can also include resources associated with the recording as a whole. For example, available scene geometry provides additional spatial context shared across frames rather than an observation tied to a single timestamp.

A spatiotemporal slice provides a reusable experimental input by bringing together low-level sensor data and the environmental and application information that contextualizes those observations. Packaging these elements together preserves the recorded experimental context, allowing researchers to repeatedly evaluate a system offline without recapturing the interaction. Different perception methods can process the same observations within the same recorded context, supporting comparisons of both their estimated outputs and their application-level effects. For example, the same slice can support comparisons of depth estimators through virtual-object occlusion.

\sysname connects \emul{capture}, \emul{evaluate}, and \emul{sharing} through spatiotemporal slices. \sysname provides core technical toolkits and frameworks for evaluation, data capture, and replay. Our capture tools assemble sensor observations and their environmental and application context into a slice. The evaluation tools replay the slice to supply recorded inputs and context to perception pipelines and applications. Researchers can then share the same slice alongside evaluation procedures and results, allowing others to reuse it across tools and experiments. Next, we introduce \sfz, our custom-built open data format.

\begin{figure}[t]
\centering
\begin{minipage}{0.95\linewidth}
\footnotesize
\begin{verbatim}
<id>-00000-of-00002.sfz      (part 0)
  session/session.json        manifest [DEFLATE]
    version, device{model,os,ar_framework}
    parts[]   file -> frame_range | attachment chunk
    attachments.scene_mesh -> scene_mesh.ply
    tracks.frames.metadata.channels
      rgb   {w,h,format: hevc_mp4 | h264_mp4 | jpeg}
      depth {w,h,format: hevc_float16 | lz4_float32
             | zstd_float32 | raw_float32_le, units}
    tracks.frames.data[]  timestamp_ns, pose,
                          intrinsics, rgb/depth refs
    tracks.imu.data[]     timestamp_ns, accel,
                          gyro, gravity  (~100 Hz)
  session/rgb.mp4             [STORED]
  session/depth.{mp4|bin}     [STORED]
<id>-00001-of-00002.sfz      (part 1: more chunks)
\end{verbatim}
\end{minipage}
\caption{Layout of a multi-part \sfz file. The sfz file contains multiple types of data tracks for different sensor and application data.}
\label{fig:sfz}
\Description{A tree listing of an SFZ archive showing session.json fields, video payloads, and a second part file.}
\end{figure}

\para{\sfz: An Open Format for Spatiotemporal Slices.}
We design \sfz as an open data format for storing and sharing spatiotemporal slices. An \sfz session (Figure~\ref{fig:sfz}) uses a ZIP-compatible archive to package sensor observations together with environmental and application context. The ZIP-based container design allows researchers to inspect and extract its contents using standard tools, simplifying integration with existing workflows.

Within a session, timestamped observations are organized into \emph{tracks}, such as camera frames and inertial measurements. Tracks retain their own sampling rates while preserving temporal relationships across sensors. A session manifest describes the recorded data and associated context, while attachments provide resources shared across the recording, such as scene geometry.

\sfz supports multiple payload encodings, allowing researchers to balance storage requirements and data fidelity. Encoding information is recorded explicitly so that tools can interpret the data consistently. Large sessions can also be split into multiple parts, with an index identifying where the data reside. This organization supports transferring and accessing selected portions of a recording without downloading the entire session.

\subsection{SensorFlex Recorder}
\label{subsec:recorder}

The recorder captures data from running interactive perception applications to construct spatiotemporal slices for evaluation. These applications record high-volume streams, introducing computation and storage overhead that can disrupt the execution being evaluated. Our design therefore aims to sustain real-time capture while minimizing interference with application execution.

\begin{figure}[t]
    \centering
    \begin{subfigure}[b]{0.485\columnwidth}
        \centering
        \includegraphics[width=\linewidth]{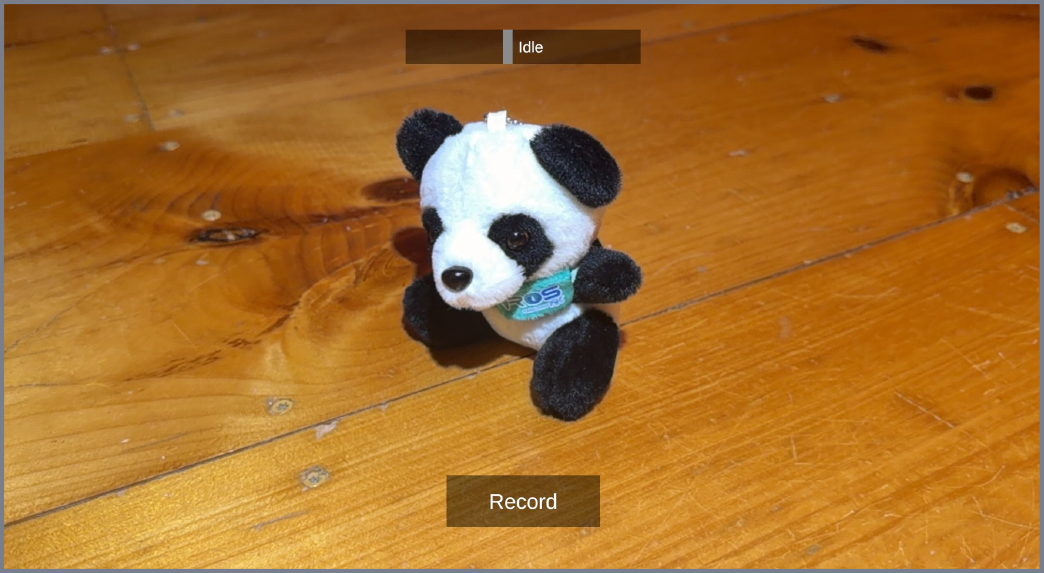}
        \caption{Capture App}
        \label{subfig:openhipe_capture}
    \end{subfigure}\hfill
    \begin{subfigure}[b]{0.485\columnwidth}
        \centering
        \includegraphics[width=\linewidth]{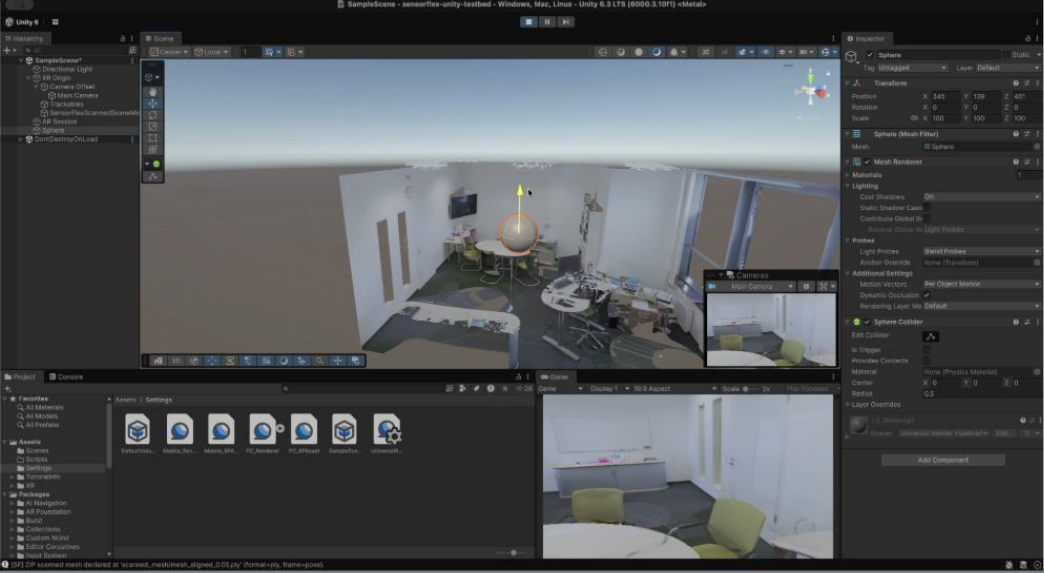}
        \caption{Replay and Simulation}
        \label{subfig:openhipe_replay}
    \end{subfigure}
    \caption{\sysname core components. Left: the recorder capturing a session on a mobile device. Right: the session data replayed in Unity through AR Foundation with the reconstructed scene mesh.}
    \label{fig:screenshots}
\end{figure}

\para{Recording architecture.}
The recorder collects observations from cameras and other available sensors, associating sensor samples with timestamps and frame metadata before passing them to platform-specific encoding and storage backends. A thin native bridge connects captured image data to hardware-accelerated encoding facilities. Specifically, we use AVAssetWriter with VideoToolbox on iOS and MediaCodec on Android. This design reduces CPU compression work, while reusable buffers limit allocation and copying. For example, the iOS backend supplies color frames through a pool of IOSurface-backed pixel buffers. The pipeline separates per-frame acquisition from encoding and writing through background queues, allowing these operations to proceed asynchronously.

\para{I/O optimizations.}
Before capture begins, the recorder initializes and pre-warms encoder sessions on background queues during a standby phase, moving startup work ahead of recording. During capture, queued encoding and background writing allow the application to acquire subsequent observations without waiting for each payload to be encoded and written. Archive construction is deferred until recording stops. A background task then waits for the encoders to finalize their streams, serializes the session manifest, and packages the payloads and associated context into an \sfz archive. Encoded video streams are included without recompression, avoiding redundant processing. Together, these optimizations reduce blocking along the capture path and move initialization and packaging work outside the recording period. In \S\ref{sec:evaluation}, our evaluation quantifies recording overhead and the performance improvements achieved by these optimizations.

\para{Applications and SDKs.}
We provide the recorder as a Unity-based application for Android and iOS, allowing researchers to capture spatiotemporal slices without developing a recording application themselves. We also provide standalone Python and C\# SDKs, enabling developers to integrate recording capabilities into their own applications and evaluation workflows. Figure~\ref{subfig:openhipe_capture} shows a screenshot of our on-device capture app.

\subsection{Replay and Simulation}
\label{subsec:player}

\para{Efficient application integration.}
We implement replay as a custom XR provider registered through Unity's XR Plug-in Management. The provider implements AR Foundation's camera, session, and occlusion subsystems, supplying recorded images, depth, and camera parameters through the interfaces an application normally uses for live sensing. Recorded poses drive the application's camera rig. Applications already using these interfaces can switch to replay with minimal changes while retaining their perception and rendering logic. For example, an AR Foundation application using ARKit or ARCore can switch to recorded inputs by selecting our replay loader in Unity's XR Plug-in Management settings, redirecting the camera, depth, and pose inputs supplied by these interfaces to the replay layer without changing the application logic that consumes them. This integration supports XR applications as well as robotics applications that consume camera, depth, and pose observations through the same interfaces.

\para{Simulation-based evaluation.}
Spatiotemporal slices provide the data foundation for reproducible evaluation by preserving recorded observations together with environmental and application context. Our replay infrastructure makes these data usable within an editable simulation environment. It supplies recorded sensor inputs and loads available scene resources, such as reconstructed meshes, into Unity, where researchers can modify perception models, virtual content, and application behavior. Together, the slices and replay infrastructure allow researchers to vary the system being evaluated while reusing the same recorded inputs and scene context.

\subsection{Human-Centered Evaluation and Community Support}
\label{subsec:human}

\para{Integration with human-centered evaluation platforms.}
\sysname provides direct integration with existing platforms for human-centered evaluation. For online perceptual studies, \sysname leverages~\cite{arcade2026} to allow researchers to replay a spatiotemporal slice with different perception models and capture the rendered outputs as study materials. Participants can then judge application-level results under consistent recorded inputs and scene context. For physical evaluations, \sysname leverages~\cite{Chhajed2026Other,ganj2023expar} to use recorded human device trajectories to guide robotic reproduction of motion, allowing different models to run with live sensor inputs under repeatable physical conditions. The recorder captures these runs as \sfz archives, connecting human-centered studies to the same data and evaluation workflow.

\para{Online community platform.}
We provide a web platform for sharing datasets and benchmarks and supporting community discussion. Researchers can publish and browse spatiotemporal slices, document evaluation tasks and protocols, and share benchmark results. Our web platform brings the resources and discussions together, helping users explore community data and compare results. This shared infrastructure supports community contributions and the continued development of evaluation resources.  Screenshots of our web platform are included in the Appendix~\ref{appendix:sec:arbot_dashboard}.
 \section{Implementation}
\label{sec:implementation}

\para{Recorder.}
The recorder uses a shared C\# capture coordinator with native platform backends. On iOS, the encoding backend uses AVFoundation and VideoToolbox; on Android, it uses MediaCodec and MediaMuxer. Color streams support H.264 or HEVC encoding. The iOS backend supplies color frames through a pool of IOSurface-backed pixel buffers, reducing repeated allocation and copying. Encoder sessions are initialized and pre-warmed on background queues before capture. During recording, encoding and writing proceed asynchronously. Depth samples are compressed with LZ4, preserving floating-point values in meters on iOS and unsigned 16-bit values in millimeters on Android. After capture stops, a background task waits for the encoded streams to close, serializes the session manifest, and constructs the \sfz archive. Encoded video streams are packaged without additional compression.
The recorder is provided as a Unity-based application for Android and iOS. Standalone C\# and Python SDKs support integration into other applications and data-processing workflows.

\para{Replay.}
The replay package targets Unity~6 and AR Foundation~6. A custom XR provider, registered through XR Plug-in Management, implements camera, session, and occlusion subsystems. These subsystems expose recorded images, depth, and camera parameters through AR Foundation interfaces, while recorded poses drive the camera rig. Applications using ARKit or ARCore through these interfaces can select the replay loader in the project settings to switch the supported inputs to recorded data. Decoded images are uploaded to GPU textures for use by the application. Playback follows recorded timestamps and supports pausing, frame stepping, seeking, and speed adjustment. Supported inputs include \sfz archives, unpacked session directories, and image sequences.

\para{Session format and processing tools.}
The \sfz format stores session metadata in \texttt{session.json} and per-frame sensor records in \texttt{frames.jsonl}. These records reference separately stored encoded image streams and depth samples. The Python reader decodes archived data for offline processing. The format supports IMU streams and scene-mesh attachments. The current mobile recorder captures color, depth, poses, and camera intrinsics; direct IMU capture and mesh export remain extensions.

\para{Evaluation and community interfaces.}
Integrations with existing human-centered evaluation platforms~\cite{arcade2026,Chhajed2026Other,ganj2023expar} use recorded sessions, rendered study stimuli, and evaluation outputs as exchange artifacts. The supporting platforms retain their respective execution environments for online studies and robotic control. The community web interface provides dataset and benchmark pages for sharing spatiotemporal slices, evaluation protocols, and results, with discussions associated with the contributed resources. \section{Evaluation}
\label{sec:evaluation}

In this section, we evaluate the system performance on the core design of \sysname's capture pipeline. We measure the end-to-end capture latency of \sysname in XR applications on commodity mobile AR devices.

\begin{table}[t]
  \centering
  \caption{Capture latency across devices. Each value is the mean over five 30-second runs; best and second results are highlighted in \raisebox{0pt}[0pt][0pt]{\colorbox{best}{\textbf{green}}} and \raisebox{0pt}[0pt][0pt]{\colorbox{second}{gray}}. Main: median per-frame time the capture blocks Unity's main thread (ms). FPS: recorded frames per second.}
  \vspace{-1em}
  \label{tab:latency}
  \small
  \setlength{\tabcolsep}{3pt}
  \resizebox{\columnwidth}{!}{\begin{tabular}{lll cc cc cc}
    \toprule
    & & & \multicolumn{2}{c}{Pixel 6a} & \multicolumn{2}{c}{iPhone 17 PM} & \multicolumn{2}{c}{Galaxy XR} \\
    \cmidrule(lr){4-5} \cmidrule(lr){6-7} \cmidrule(lr){8-9}
    Method & Enc. & IO & Main & FPS & Main & FPS & Main & FPS \\
    \midrule
    Ours              & HEVC & Async & \cellcolor{best}\textbf{1.84} & \cellcolor{best}\textbf{29.99} & \cellcolor{best}\textbf{0.75} & \cellcolor{best}\textbf{30.03} & \cellcolor{best}\textbf{1.08} & \cellcolor{best}\textbf{24.03} \\
    Native enc. only  & HEVC & Sync  & 14.50 & \cellcolor{second}29.97 & 13.34 & \cellcolor{best}\textbf{30.03} & 12.63 & \cellcolor{best}\textbf{24.03} \\
    Async IO only     & JPEG & Async & \cellcolor{second}6.48 & 28.57 & \cellcolor{second}1.14 & \cellcolor{best}\textbf{30.03} & \cellcolor{second}9.27 & \cellcolor{second}20.02 \\
    Unity sync        & JPEG & Sync  & 38.92 & 21.81 & 13.07 & \cellcolor{second}30.01 & 57.96 & 14.88 \\
    \bottomrule
  \end{tabular}}
  \vspace{-1em}
\end{table}

\subsection{Experiment Setup}
\label{sec:eval:setup}

\textbf{Devices.}
We evaluate the \sysname capture pipeline on three mobile AR devices running different platforms: \1 a Google Pixel 6A smartphone, \2 an Apple iPhone 17 Pro Max, and \3 a Samsung Galaxy XR headset.
To avoid thermal throttling biasing the results, the device starts each run only after its battery temperature drops below 36\,\textdegree{}C, and we interleave the evaluated pipelines in a round-robin order. Each run records for 30 seconds after an 8-second warm-up following AR session initialization, with the device mounted on a tripod facing the same indoor scene. We repeat each configuration five times and report the average across runs.

\para{Dataset.}
For the storage and data quality evaluation, we use the ScanNet++~\cite{yeshwanth2023scannetpp} indoor scene data.
Our tests include 10,632 synchronized frames of 1920$\times$1440 color images and 256$\times$192 LiDAR depth maps stored as 16-bit millimeter values.

\para{Baselines.}
To evaluate end-to-end latency, we compare the \sysname capture pipeline against three alternative capture pipeline designs. \1 \emph{Native enc. only} uses the same hardware video encoder as \sysname but performs IO synchronously. \2  \emph{Async IO only} converts each camera image with Unity's \texttt{XRCpuImage.Convert} and encodes it as a JPEG with Unity's \texttt{ImageConversion} API on a background worker thread, which reflects how a Unity developer would add asynchronous IO without native encoding. \3 \emph{Unity sync} performs the same conversion, JPEG encoding, and file write entirely on the main thread.
To evaluate storage efficiency and data quality, we compare the H.264 and HEVC video encodings used by \sysname against raw NV12 color and per-frame JPEG compression. For depth, we compare raw 16-bit data against lossless per-frame compression using LZ4 and Zstandard.

\para{Evaluation Metrics.}
For latency, we measure the \emph{main-thread time}, i.e., the time the capture callback blocks Unity's main thread per camera frame. We also report the \emph{recorded frame rate} and count camera frames that are dropped or never delivered to the application. For storage, we report the data rate in MB per minute of recording. For color quality, we use PSNR computed in RGB against the original images, which includes the loss from 4:2:0 chroma subsampling that every video encoding shares. For depth quality, we use the mean absolute error (MAE) in millimeters and the absolute relative error (AbsRel) over valid depth pixels.

\subsection{End-to-End Capture Latency}
\label{sec:eval:latency}

Table~\ref{tab:latency} summarizes the results. \sysname blocks Unity's main thread for only 1.84 ms per frame, 87.3\% and 95.3\% less than \emph{Native enc. only} (14.50 ms) and \emph{Unity sync} (38.92 ms), and stays below 4.86 ms for 95\% of frames. Removing either key design increases this cost: synchronous IO makes the main thread wait for the hardware encoder, and Unity's APIs require converting each camera image to RGB on the main thread (6.24 ms) even when encoding is offloaded. This cost determines whether a pipeline keeps up with the camera. \sysname records all 30 frames per second, whereas \emph{Async IO only} drops 4.8\% of frames because its JPEG worker cannot keep up, and \emph{Unity sync} exceeds the 33.3 ms frame budget, recording only 21.81 fps and lowering the AR application's own frame rate to 21.75 fps.

\subsection{Storage and Data Quality Trade-Off}
\label{sec:eval:storage}

\begin{figure}[t]
\centering
    \begin{minipage}{.8\linewidth}
        \centering
        \includegraphics[width=\linewidth]{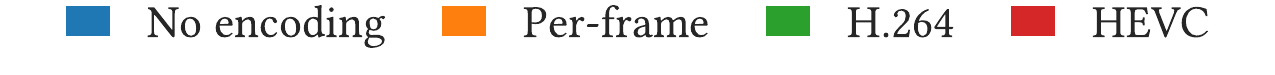}
    \end{minipage}
    \vspace{-.5em}

    \begin{subfigure}[b]{0.485\columnwidth}
        \centering
        \includegraphics[width=\linewidth]{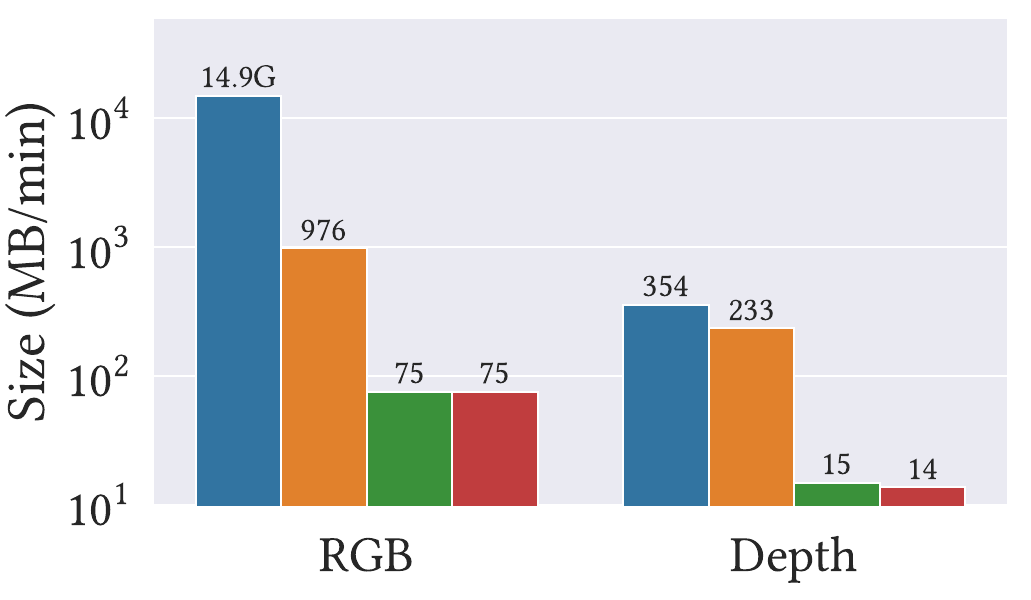}
        \vspace{-1.5em}
        \caption{Storage Usage Overview}
        \label{subfig:storage_overview}
    \end{subfigure}\hfill
    \begin{subfigure}[b]{0.485\columnwidth}
        \centering
        \includegraphics[width=\linewidth]{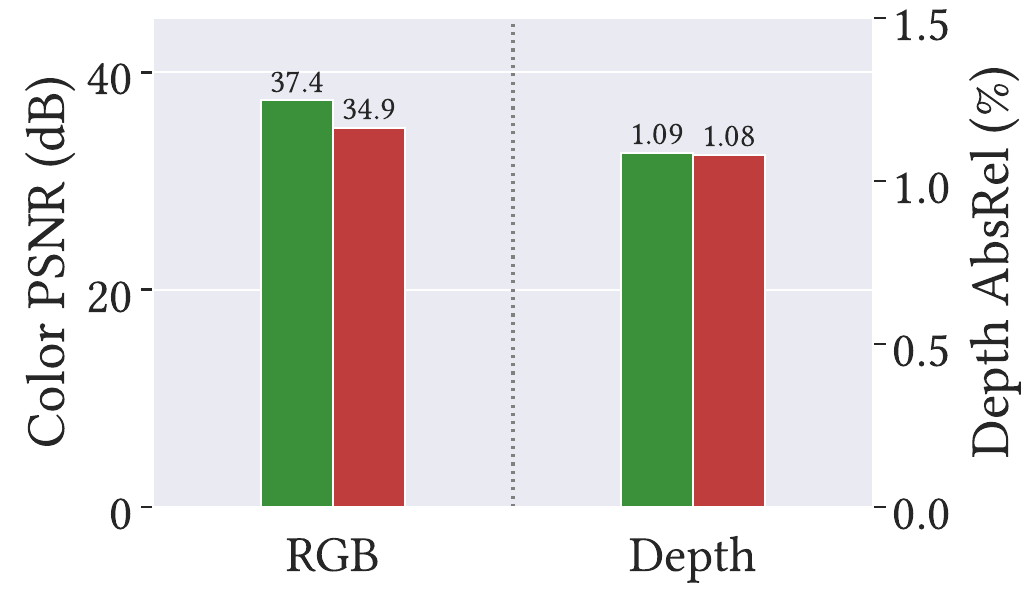}
        \vspace{-1.5em}
        \caption{Data Accuracy Overview}
        \label{subfig:accuracy_overview}
    \end{subfigure}
    \vspace{-1em}
    \caption{Storage usage and data accuracy tradeoff for different compression methods.
        \textnormal{(a) Hardware video encoding at \sysname's default bitrates reduces storage by 199x for color and 24x for depth compared to no encoding. (b) Color PSNR (left axis) and depth AbsRel (right axis) of the same video encodings.}
    }
    \vspace{-1em}
    \label{fig:eval_storage_accuracy}
\end{figure}

Figure~\ref{subfig:storage_overview} compares the storage usage of each encoding. Without encoding, color data at 1920$\times$1440 and 60 fps requires 14,930 MB per minute; hardware H.264 and HEVC encoding at 10 Mbps reduce this to 75 MB per minute, 199X smaller than no encoding and 13X smaller than per-frame JPEG. For depth, lossless LZ4 compression reduces the size from 354 MB to 233 MB per minute (1.52X), while depth video at 2 Mbps reduces it to 14.8 MB (H.264) and 13.6 MB (HEVC) per minute (24X and 26X). Figure~\ref{subfig:accuracy_overview} shows the accuracy cost of these savings.  Within a recording, color quality varies mainly with scene texture rather than camera motion. Depth video achieves an AbsRel of 1.09\% (H.264) and 1.08\% (HEVC).

These results reveal a trade-off between storage size and data fidelity that differs between data types, which motivates \sysname's choice of different default encodings for color and depth. Color accounts for 98\% of the uncompressed data, and hardware video encoding reduces it by 199X at a moderate and configurable quality loss (e.g., 42.8 dB at 40 Mbps), \emph{so \sysname encodes color as video by default}. Depth is small even with lossless compression, and encoding it as video saves only another 3.4X of the total storage while introducing a systematic error of about 2 cm. Because this quantization is linear over 0--10 m, the absolute error stays near-constant across depth ranges, so the relative error grows from 0.3\% at 6 m to 3.5\% at 0.5 m, where users typically interact with virtual content. \sysname therefore \emph{stores depth losslessly with LZ4 by default}, which reduces total storage on ScanNet++ by 50X compared to no encoding, and offers depth video as an option for long-duration recording.

 \section{Case Study I: Perceptual Evaluation of Mobile AR Lighting Estimation}
\label{sec:case_lighting}

Our first case study investigates how lighting estimation affects users'
perception of virtual objects in AR. Lighting estimation methods recover
scene illumination from camera observations and use it to render virtual
objects consistently with their surroundings~\cite{xihe_mobisys2021,
zhao2022litar,pointar_eccv2020,zhao2025clear}. Numerical comparisons against
captured lighting provide useful measures of estimation accuracy.
However, these measures do not directly establish how users perceive the
rendered objects during interaction. We use \sysname to connect these
measurements with an interactive AR game in which participants identify
virtual objects in a physical room.

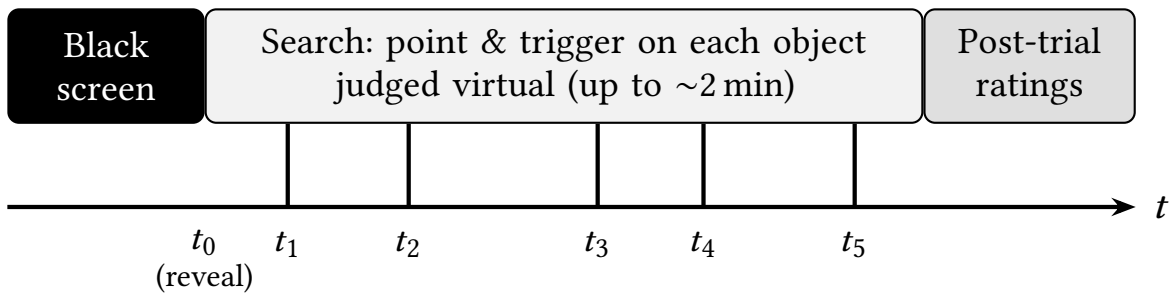
\begin{figure}[t]
  \centering
  \begin{tikzpicture}[font=\footnotesize,
      ph/.style={draw, rounded corners=2pt, minimum height=0.75cm, align=center, inner sep=2pt},
      ev/.style={-{Stealth[length=1.6mm]}, thick}]
    \node[ph, fill=black, text=white, text width=1.15cm] (blk) at (0,0) {Black\\screen};
    \node[ph, fill=gray!10, text width=4.6cm, right=0pt of blk] (srch) {Search: point \& trigger on each object\\judged virtual (up to $\sim$2\,min)};
    \node[ph, fill=gray!25, text width=1.25cm, right=0pt of srch] (q) {Post-trial\\ratings};
    \draw[ev] ([yshift=-0.55cm]blk.south west) -- ([yshift=-0.55cm]q.south east) node[right] {$t$};
    \node[below=0.59cm of blk.south east, anchor=north, align=center, font=\scriptsize] {$t_0$\\(reveal)};
    \foreach \x/\l in {0.55/1,1.35/2,2.6/3,3.3/4,4.3/5}{
      \draw[thick] ([xshift=\x cm]srch.south west) -- ++(0,-0.55);
      \node[font=\scriptsize, anchor=north] at ([xshift=\x cm, yshift=-0.6cm]srch.south west) {$t_{\l}$};
    }
\end{tikzpicture}
  \vspace{-1em}
  \caption{Structure of one trial in Case Study I. Five virtual objects are placed while the view is black. After the reveal at $t_0$, the participant selects the objects in the order in which they look virtual. Each participant completes five trials.}
  \label{fig:trial}
  \Description{Timeline of a trial: black screen, search phase with five detection events, and post-trial ratings, with a list of logged data.}
\end{figure}

\subsection{Motivation}
\label{subsec:case_lighting_motivation}

\para{Lessons from prior evaluation.}
The evaluation of recent lighting estimation research works~\cite{wang2022stylelight,zhao2025clear} usually includes online studies in
which participants rated screenshots of virtual objects rendered under
different lighting conditions. The study compared several lighting
estimation methods with physically captured HDR environment maps.
Participants rated rendering quality on a seven-point scale without
knowing which method produced each image.

This study revealed several practical limitations. First, screenshots
provide a fixed view of an AR scene. Participants cannot move around
the objects or observe how their appearance changes with viewpoint.
Second, object placement can affect perceived realism independently
of lighting. For example, an object floating above a surface may appear
implausible even when its lighting matches the room. Third, long surveys
can reduce participant engagement and lead to rushed responses.
We believe these observations show that the online study fundamentally misaligns with the goal of evaluating perceptual qualities of mobile AR lighting estimation.

\para{Interactive perceptual evaluation.}
To address the limitations in the online study, we investigate how lighting estimation quality affects the perception
and identification of virtual objects in AR. Our hypothesis is that an interactive evaluation environment can provide more insights than online studies. In particular,
inconsistent lighting makes virtual objects stand out from their
surroundings, allowing participants to identify them sooner.
Conversely, objects rendered with lighting that matches the scene may
be harder to distinguish from physical objects. We examine this
hypothesis through detection time, selection order, gaze, and
participant feedback. Detection behavior provides an indirect measure
of visual consistency, which we interpret alongside other factors
such as object material and placement.

\subsection{Study Design}
\label{subsec:case_lighting_design}

\para{Game-based study.}
Participants play an object-finding game in a room furnished as an
office. Their goal is to identify virtual objects among the physical
contents of the room. The virtual objects remain fully visible and
stationary at plausible locations, such as on a desk or shelf.
Participants can select objects with a tracked controller.

\begin{table}[t]
  \centering
  \small
  \caption{Virtual objects per trial. M: matte; Me: metallic; MM: mixed matte-metallic; G: glass. No object or category repeats within a trial or across trials.}
  \vspace{-1em}
  \label{tab:objects}
  \setlength{\tabcolsep}{3pt}
  \begin{tabular}{@{}cp{0.86\linewidth}@{}}
    \toprule
    \textbf{Trial} & \textbf{Objects (material)} \\
    \midrule
    1 & Ceramic coffee mug (MM), metal pen holder (Me), cloth notebook (M), desk plant in plastic pot (M), chrome picture frame (Me) \\
    2 & Stainless-steel water bottle (Me), leather mousepad (M), plastic stapler (MM), acrylic pen stand (MM), brushed-metal desk lamp (Me) \\
    3 & Wooden tissue box (M), glazed ceramic plate (MM), glass paperweight (Me/G), cardboard shipping box (M), rounded aluminum picture frame (Me) \\
    4 & Monitor riser stand (M), plastic headphones (MM), ceramic vase (MM), polished-metal thermos (Me), cork bulletin board (M) \\
    5 & Cloth chair armrest (M), brushed-steel letter tray (Me), plastic storage bin (MM), metallic mug (Me), ceramic figurine (M) \\
    \bottomrule
  \end{tabular}
\end{table}

\para{Trial procedure.}
Each participant completes five trials, with five virtual objects and
a different starting position in each trial. At the beginning of a trial,
the application obscures the participant's view with a black screen
while placing the objects at predefined locations in the room.
Each object is assigned a lighting condition according to the study's
randomization and counterbalancing scheme. All objects remain stationary
once the scene is revealed.

Participants are instructed to find the virtual objects as quickly
and accurately as possible, selecting them in the order in which they
notice that they appear virtual. They can look around the room and
inspect the objects from different viewpoints. To report a selection,
the participant points at an object with the tracked controller and
presses the trigger. The application records the selected object's
identity, lighting condition, and selection timestamp. We measure
detection time from the moment the scene is revealed and derive
detection order from the sequence of selections.
Figure~\ref{fig:trial} illustrates this procedure.

A trial ends when the participant has selected all five objects or
the two-minute time limit is reached. Objects that remain unselected
are recorded as undetected. After each trial, participants answer
brief questions about realism and immersion and can comment on
what made particular objects appear virtual. Short breaks separate
the trials, and the full session is designed to take less than
30 minutes, including instructions and practice. Different object
instances are used across trials to reduce the chance that
participants recognize virtual objects from earlier exposure.

\para{Object selection.}
We select common office objects that fit naturally into the study room.
Objects within a trial span different categories to reduce reliance
on category-based search strategies. We also include different
materials because lighting errors may affect matte and reflective
surfaces differently. Table~\ref{tab:objects} lists the proposed object
sets. Object scale, placement, and asset quality are checked during
piloting to reduce visual cues unrelated to lighting.

\para{Physical environment.}
The study uses the same office setup for all participants.
We cover the windows and use fixed artificial lighting to reduce
changes in illumination between sessions. We document the lighting
and room arrangement and check the headset's camera settings before
the study. These controls reduce environmental variation while
allowing participants to inspect the scene through natural movement.

\para{Lighting conditions.}
We compare physically captured lighting with algorithm-estimated
lighting. For the captured reference, we acquire an HDR environment
map using a mirror-ball light probe~\cite{debevec2006image}. The probe
is photographed at multiple exposures, which are combined to recover
the room's illumination.

For estimated lighting, candidate methods process recorded camera
observations of the room. These methods may include
CleAR~\cite{zhao2025clear},
DiffusionLight~\cite{Phongthawee2023DiffusionLight}, and
StyleLight~\cite{wang2022stylelight}.
We compute the estimates before the participant sessions so that
the lighting inputs remain consistent across repeated trials.
Lighting assignments are randomized and counterbalanced across
participants to separate lighting effects from differences between
objects and placements.

\begin{figure}[t]
    \centering
    \begin{subfigure}[b]{0.485\columnwidth}
        \centering
        \includegraphics[width=\linewidth]{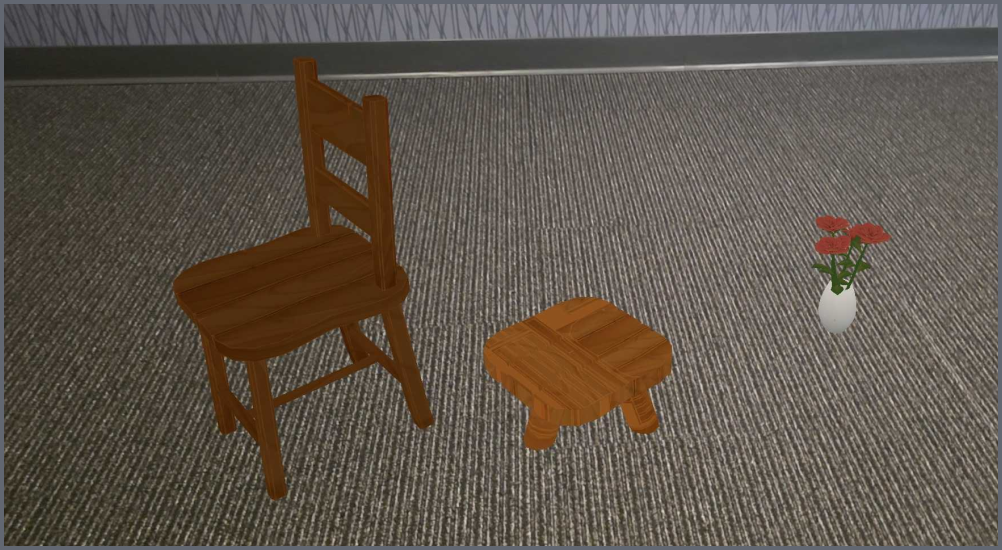}
\label{subfig:study1_objects1}
    \end{subfigure}\hfill
    \begin{subfigure}[b]{0.485\columnwidth}
        \centering
        \includegraphics[width=\linewidth]{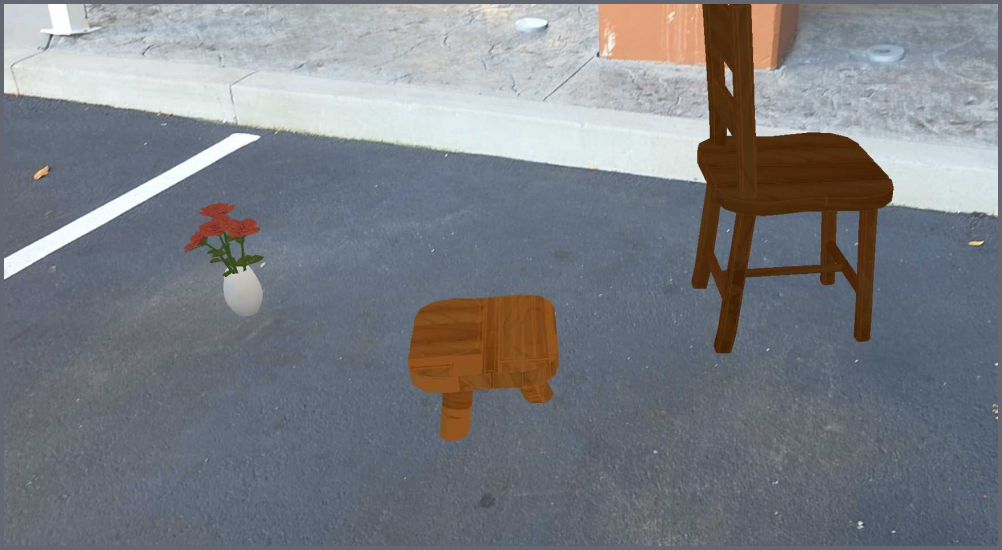}
\label{subfig:study1_objects2}
    \end{subfigure}
    \vspace{-1em}
    \caption{Screenshots of the AR game. Our AR game includes objects under different lighting conditions. We showcase the rendering results of these objects in two environmental lighting conditions.}
    \label{fig:case_study1_screenshots}
\end{figure}

\para{Study implementation.}
The study application is implemented in Unity and runs on a
Galaxy XR headset with passthrough, eye tracking, and tracked
controllers. Before the game begins, we scan the room to establish
spatial tracking and reduce tracking issues during the trials.
The application renders each virtual object with physically based
materials under its assigned lighting condition and records
controller selections, head poses, and gaze samples.
Sessions are conducted individually in the same physical space.
Figure~\ref{fig:case_study1_screenshots} shows the screenshots of the AR app built with \sysname tools and frameworks.

\subsection{Support from \sysname}
\label{subsec:case_lighting_openhipe}

\para{Game implementation.}
\sysname connects data capture, model comparison, and preparation of
the interactive study. We first use the SensorFlex recorder to capture
\sfz sessions of the study room under the fixed lighting setup.
These recordings provide a common set of camera observations for
the candidate lighting estimators. Through the Python SDK, researchers
can access the recorded frames, run each estimator, and compare its
outputs with the captured HDR reference.

The recorded sessions also support previewing the study in Unity.
Researchers can replay the observations and inspect virtual objects
under each candidate lighting condition before recruiting participants.
These previews help check rendering and object placement.
A live pilot is still needed to assess search difficulty, interaction,
and eye-tracking quality.

During participant sessions, the study application records responses
together with the object and lighting assignments. Linking these logs
to the source recordings and model outputs allows researchers to
compare numerical estimation accuracy with participant behavior.

\subsection{Takeaways}

An interactive AR game provides a practical way to study how lighting
estimation affects users' perception of virtual content. Object selections,
detection times, and gaze complement numerical accuracy metrics with
observations of user behavior during interaction. \sysname supports this
evaluation by connecting recorded sensor inputs, model outputs, and
replay-based previews with the participant study. However, detection
behavior also depends on object appearance, placement, and participant
search strategies, so it must be interpreted alongside subjective feedback
and experimental controls. The same approach could be extended to study
other aspects of AR rendering, such as material appearance and
depth-based occlusion.
 \section{Case Study II: Repeatable Human-in-the-Loop Evaluation with a Robotic Manipulator}
\label{sec:case_arbot}

Human-in-the-loop studies has an inherent reproducibility problem. Two runs of an interactive perception system can never be compared under identical conditions when a person moves the device, because no person moves the same way twice. Human testers cannot reliably reproduce the same motion across trials due to biomechanical variability, fatigue, and natural tremors, so it is hard to tell whether a tracking failure was caused by the algorithm or by an erratic user movement. It is also time-consuming and even impractical to have human users repeatedly test different baselines. Our second case study demonstrates \sysname's integration with ARBot~\cite{Chhajed2026Other}, a robotic manipulator teleoperation framework that can capture human motion and accurately replays it on a robotic manipulator. This case study showcases \sysname's utility in supporting robotic-centric evaluation studies.

\subsection{Setup}
\label{subsec:case_arbot_setup}

\para{Pipeline.}
ARBot is a three-stage pipeline. The \emph{capture} stage records natural human motion through two interfaces. The \emph{control} stage processes these inputs through a Quadratic Programming (QP) controller that acts as a proactive safety filter. The \emph{replay} stage drives the robotic arm to execute the target trajectory. The position-based control approach was validated on OpenManipulator-X and the PiPER 6-DoF arms. For the user study, the dataset below was collected on the PiPER arm.

\begin{figure}[t]
  \centering
\includegraphics[width=\linewidth]{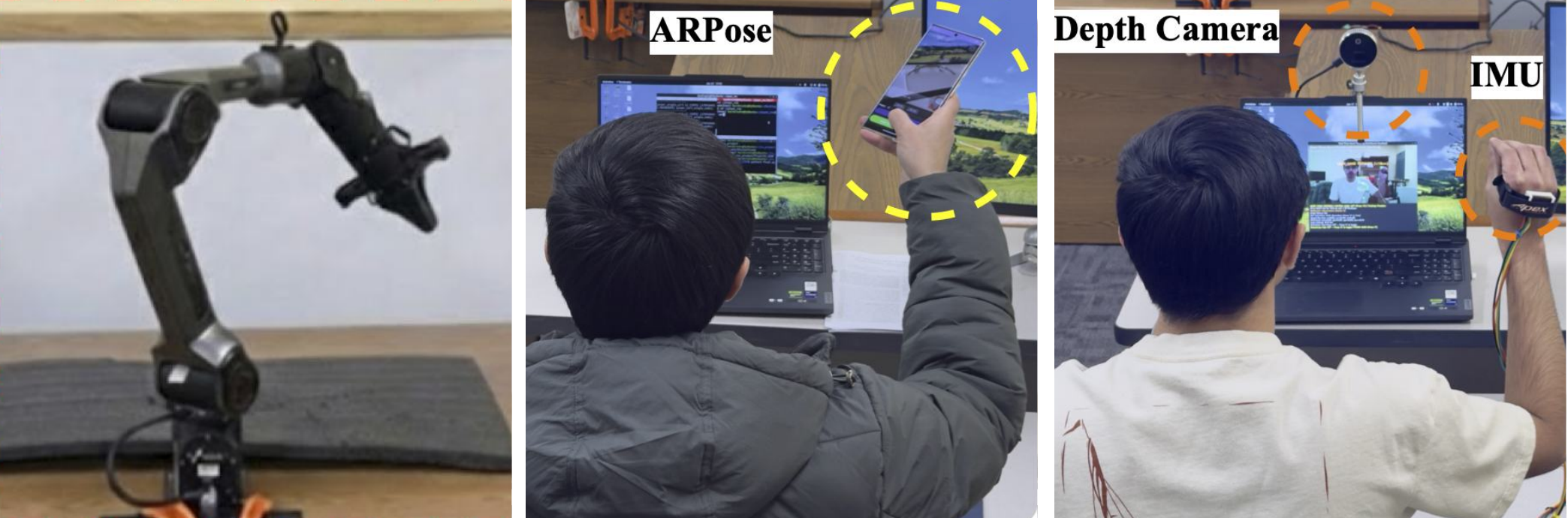}
  \caption{ARBot~\cite{Chhajed2026Other} in action. Human motion is captured with the ARPose mobile application (middle) or the CV+IMU interface (right) and replayed by the robotic manipulator (left).}
  \label{fig:case_arbot_setup}
  \Description{A user holds a smartphone running the ARPose app in the middle; a user's hand with a wrist-worn IMU is on the right; a robotic arm executing a trajectory is on the left.}
\end{figure}

\para{Capturing human motion.}
ARBot provides two capture interfaces (Figure~\ref{fig:case_arbot_setup}). \emph{ARPose} is an Android application that uses ARCore visual-inertial odometry to turn a smartphone into a source of 6-DoF pose data, so the user's motion is captured while they interact with a handheld AR device. \emph{CV+IMU} is a touchless interface that combines a depth camera (Intel RealSense) with a wearable IMU; the 200\,Hz IMU stream maintains rotational fidelity during fast motion when vision alone may lose tracking. The CV+IMU interface also supports an autopilot mode that drives the manipulator through standardized geometric trajectories (\eg circles and squares) with sub-centimeter precision, for reproducible benchmarking without human input. Before transmission, ARPose rotates ARCore's Y-up poses into the robot's Z-up base frame, so that forward motion of the phone maps to forward motion of the arm.

\para{Reproducing motion.}
The control pipeline runs at 200\,Hz in three steps. A Newton-Raphson inverse kinematics solver with damped least squares finds a joint configuration close to the target pose while remaining stable near singularities. A QP solver (OSQP) then computes the joint velocity closest to the one needed to reach that configuration, subject to joint velocity limits, so that the command never violates hardware limits even when the user makes a sudden, erratic movement. Finally, the safe velocity is integrated into a position command for the robot's low-level controller. Commanding positions rather than velocities makes the robot fail-safe. In other words, if packets are lost, it stops at the last valid target instead of continuing to move.

\para{Dashboard.}
We develop an interative evaluation dashboard for ARBot as part of the integration (see Appendix~\ref{appendix:sec:arbot_dashboard} for a screenshot). It guides researchers through motion capture, replay, and analysis using a common protocol. Researchers can run a session from a single browser page without manually managing ROS~2 processes. In this process, the dashboard starts, stops, and monitors the robot driver, pose filter, and inverse kinematics. It also manages the bridges for both capture interfaces. Researchers can use a simulated arm for practice or the physical PiPER arm for experiments. A status banner provides step-by-step guidance and indicates when the physical arm is powered. A global stop control halts the pipeline.

During a session, the dashboard displays a live digital twin of the arm. Camera views show the CV+IMU input and the experiment area. A tracking chart compares target and executed positions. To evaluate repeatability, researchers enter a participant ID and record a movement. They can then replay the movement $N$ times on the robot. The results panel reports inter-trial variability using two alignment methods. Temporal alignment compares positions at the same elapsed time. Path-based alignment compares corresponding locations along the trajectory. The panel also reports lag, path error, and orientation spread.

Researchers can customize the panel layout to suit their experiment. A shared timecode overlay and synchronization marker help align screen recordings, webcam video, and robot joint data. Together, these features provide a consistent procedure for running and recording sessions. This consistency facilitates comparison and repetition of experiments across participants, researchers, and sessions.

\begin{figure*}[t]
  \centering
  \includegraphics[width=\textwidth]{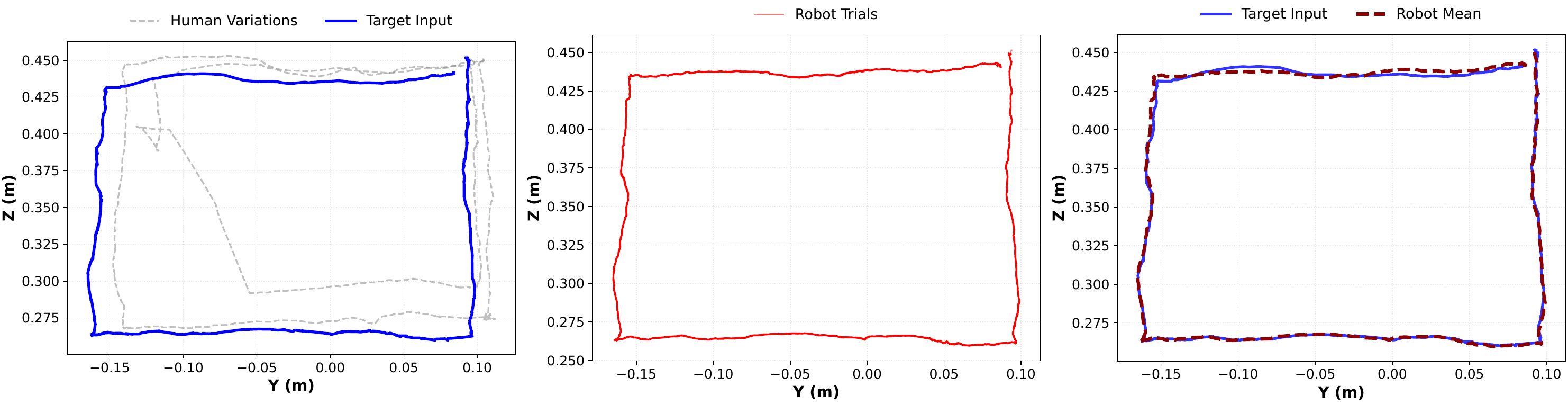}
  \caption{Repeatability Comparison. Left: three human trials, showing large variation (ITV $\approx$ 36.9\,mm). Center: 25 robot replays of one human trajectory, showing near-perfect overlap (ITV $\approx$ 0.27\,mm, about 135$\times$ lower). Right: the target input against the mean of the robot replays.}
  \label{fig:case_arbot_results}
  \Description{Three-dimensional trajectory plots. Three human trials of a rectangle show visible spread; five robot replays of one trial overlap almost exactly.}
\end{figure*}

\subsection{Methodology}
\label{subsec:case_arbot_method}

\para{User study.}
In an IRB-approved study, 11 participants (aged 21-29) teleoperated the manipulator with both interfaces in counterbalanced order, while seeing their trajectory relative to the target path on a monitor. The apparatus consisted of the PiPER arm, a host workstation running the ROS2 control stack, an Intel RealSense L515 camera with an MPU-9250 wrist IMU (CV+IMU), and a Google Pixel 6 Pro running ARPose. In Task~1, participants traced a square (sharp corners), a circle (constant curvature), and an S-shape (free-form curve). In Task~2, they traced a rectangle three times in a row ($H_1$--$H_3$), after which the robot autonomously replayed $H_1$ five times ($R_1$--$R_5$).

\para{Dataset.}
The study produced 132 trajectories logged at 100\,Hz: 66 shape-tracing trajectories from Task~1 and 66 repeatability trajectories from Task~2. Each log contains the time-synchronized target human pose and the pose executed by the manipulator, together with per-frame inverse kinematics delay, end-to-end latency, and synchronization deltas.

\para{Metrics.}
We report \1 \emph{end-to-end latency} from sensor capture to robot actuation command, \2 \emph{absolute trajectory error} (ATE), the RMSE between the commanded and executed paths, and \3 \emph{inter-trial variability} (ITV), the mean standard deviation of position at corresponding time-aligned waypoints across repeated trials. Workload and usability were measured with NASA-TLX and SUS.

\subsection{Results}
\label{subsec:case_arbot_results}

\begin{table}[t]
  \centering
  \small
  \caption{ARBot motion fidelity and repeatability ($N=11$). Latency and ATE are computed over the 66 shape-tracing trajectories; ITV is averaged over participants.}
  \vspace{-1em}
  \label{tab:case_arbot}
  \setlength{\tabcolsep}{3pt}
  \begin{tabular}{@{}lcccc@{}}
    \toprule
    \textbf{Interface} & \textbf{Latency (P50)} & \textbf{ATE (P50/P95)} & \textbf{Human ITV} & \textbf{Robot ITV} \\
    \midrule
    ARPose & 19.5\,ms & 5.0 / 39.7\,mm & 75.59\,mm & 7.40\,mm \\
    CV+IMU & 90.5\,ms & 5.0 / 26.8\,mm & 46.48\,mm & 13.73\,mm \\
    \bottomrule
  \end{tabular}
\end{table}

\para{The robot follows human motion accurately.}
Both interfaces achieve a median ATE of about 5.0\,mm (Table~\ref{tab:case_arbot}). ARPose has a lower median latency (19.5\,ms) than CV+IMU (90.5\,ms), for which depth processing and skeletal inference on the host are the main bottleneck. CV+IMU has better worst-case stability (P95 ATE 26.8\,mm vs.\ 39.7\,mm), likely because VIO occasionally loses tracking features during rapid device motion. Errors on the square concentrate at the 90-degree corners, where the QP filter limits acceleration and smooths the corner; the circle and S-shape show a uniformly low error.

\para{The robot repeats motion far more consistently than people.}
With ARPose, the average human ITV is 75.59\,mm, while the robot's ITV when replaying a recorded trajectory is 7.40\,mm, a 10.2$\times$ improvement in consistency. With CV+IMU, ITV drops from 46.48\,mm to 13.73\,mm. Figure~\ref{fig:case_arbot_results} shows a representative participant: the robot filters out the stochastic nature of human motor control while preserving the intent of the original trajectory.

\para{Both interfaces are usable.}
Workload was nearly identical (NASA-TLX: ARPose $M=28.4$, CV+IMU $M=28.6$), and both achieved high usability (SUS: ARPose 81.1, CV+IMU 79.5). Seven of 11 participants preferred ARPose for its tactile feedback and lower perceived latency; four preferred CV+IMU for its hands-free operation.

\subsection{Takeaways}

A robotic manipulator can act as a precise, programmable proxy for human motion in AR evaluation. ARBot reproduces recorded human motion with sub-centimeter median error and about an order of magnitude less inter-trial variability than people, enabling repeatable evaluations of different interactive perception tasks. Its long-tail CV+IMU latency remains a limitation, which could be reduced by offloading skeletal inference to edge accelerators and adding an Extended Kalman filter. \section{Lessons Learned}
\label{sec:experience}

In this section, we briefly describe the valuable lessons we learnt over the past few years in designing, implementing, and maintaining the \sysname ecosystem, focusing on the XR and the robotic integration studies we did.

\para{Lesson \#1. Record heterogeneous sensor data consistently across platforms.} One of the key features of \sysname is the ability to capture spatiotemporal slices accurately. To support different interactive perception systems, we needed to record multiple sensor streams at different sampling rates and preserve their timestamps. This lets us pair each image with the corresponding camera pose so that the virtual overlay appears in the right place during replay. We also record the unit of each depth channel so replay software can interpret data from different devices. For example, ARKit reports scene depth in meters, whereas ARCore returns its 16-bit depth images in millimeters~\cite{appleARKitDepthData,googleARCoreDepthImage16}. In the integrated ARBot study~\cite{Chhajed2026Other}, we convert the phone's Y-up poses to the robotic arm's Z-up coordinate frame before sending them to the controller for replay.

\para{Lesson \#2. Be mindful of recording overhead during interaction.} When deploying the recorder on mobile devices, we learned to keep recording work from interrupting the interaction we wanted to capture. In our first iOS implementation, pressing record started the hardware encoder on the application's main thread. The application briefly froze when recording started. We now prepare the encoder on a background queue before the user presses record. We also wait until recording ends to assemble the archive, since the application does not need the finished file while the user is moving.

\para{Lesson \#3. Use downstream applications to refine capture and replay.} We iterated the design and implementation of \sysname based on the downstream interactive systems we aim to support and what is lacking in the existing evaluation capabilities. For example, to support the evaluation of interactive lighting estimation in our AR lighting game (\S\ref{sec:case_lighting}), we needed to understand that a button press alone could not tell us whether participants found objects faster under one lighting condition than another. We therefore designed the game to log the selected object, its lighting condition, and the time from scene onset to selection. In robotic replay (\S\ref{sec:case_arbot}), we recorded the target path and the path the arm actually followed on each trial. The arm could cut the same corner on every trial. Comparing its path with the target shows how accurately it followed the intended motion. Comparing its paths across trials shows how consistently it repeated that motion.

\para{Lesson \#4. Make replay behavior observable.}
We learned that replay tools need to help researchers inspect what
happened during an experiment.
In the ARBot integration, a live view of the arm shows its movement,
but does not reveal how closely it follows the recorded trajectory.
We therefore display the target and executed positions together.
This comparison helps researchers identify where the arm deviates
from the target and whether it falls behind.
Researchers can then examine the same event across these views.
These features make it easier to investigate unexpected results
and assess whether a replay is suitable for the intended comparison.

\para{Lesson \#5. Be explicit about what replay preserves.}
Replay makes selected aspects of an experiment repeatable, but it
does not reproduce the entire interaction.
A recorded spatiotemporal slice preserves the observations and
context captured during one execution.
It does not capture how a user might respond to a different
perception result.
Similarly, ARBot can repeat a recorded movement, but that movement
does not adapt to changes in the AR output.
This distinction matters when interpreting evaluation results.
Controlled replay helps isolate system differences under a common
input or motion.
Live user studies are still needed to understand how those
differences affect user behavior.
 \section{Discussion and Limitations}
\label{sec:discussion}

We designed the replay protocol to hold sensor inputs fixed while we compare perception models. We can change the model, but we cannot recover a view that the camera never recorded. Our mobile recorder captures only some of the data that \sfz can store. For example, we support inertial measurements and scene meshes in the \sfz format, but we have not yet implemented direct inertial capture or mesh export in the mobile recorder. Our current evaluation of \sysname (\S\ref{sec:evaluation}) is limited to recording overhead, storage cost, and data fidelity for specific devices and encodings. To understand how well \sysname works across the range of devices used in research labs, we would need to partner with interactive perception researchers and repeat these measurements using a shared slice and protocol.

To support reuse across labs, we plan to document how each slice was collected and how it may be used~\cite{GebruEtAl2021Datasheets}. Protecting privacy is an inherent challenge when we capture data about people and their surroundings. We currently rely on researchers to follow standard privacy protocols and remove sensitive information about bystanders and private rooms before releasing their data. Adding automatic redaction to \sysname would help researchers prepare recordings for release.

We used the two case studies to demonstrate what researchers can do with \sysname. In our AR lighting study (\S\ref{sec:case_lighting}), we built a headset game to test whether people identify virtual objects more quickly when the lighting on those objects is inconsistent with the room. However, we do not yet have participant results from this study to support the hypothesis. What we have done is mainly to showcase the utility of \sysname in preparing and setting up an interactive perception study. In the integrated ARBot study (\S\ref{sec:case_arbot}), we measured replay accuracy and repeatability captured by the ARPose application, assuming the captured motion represents the ground truth mobile device motion.  \section{Related Work}
\label{sec:related}

\para{Human-centered evaluation of interactive perception.} When people move to inspect a scene, their actions determine which observations a perception system receives~\cite{bohg2017interactive}. This matters even for a task as familiar as judging whether a virtual object belongs in a room. Giroux et al.~\cite{Giroux2024Other} found that individual image-quality metrics did not reliably predict which lighting estimate observers preferred. ARCADE connects model outputs to visual judgments in AR~\cite{arcade2026}, while EvaluatAR replays common inputs across headsets to compare bystander privacy techniques~\cite{bukhari2026evaluatar}. We designed \sysname to support studies like these across the sensing, understanding, and action stages (\S\ref{sec:interaction_workflow}). We capture a device's observations once and replay them through different models to compare the feedback each model would present. We can then use those outputs in a live task, such as our object-finding game (\S\ref{sec:case_lighting}), to study how people respond.

\para{XR systems and benchmarks.} ILLIXR exposes the components of an XR runtime so researchers can measure how a change in one component affects the system as a whole~\cite{huzaifa2021illixr}. XRBench focuses on inference, evaluating concurrent model workloads against timing, energy, and model-quality requirements~\cite{kwon2023xrbench}. At the device level, Hu et al.\ compare spatial tracking on five commercial XR devices under the same motion and scene conditions~\cite{hu2025xr}. Other platforms provide infrastructure for running experiments. ARFlow streams sensor data from mobile AR devices to a researcher's server~\cite{zhao2024arflow}, and the ExpAR prototype lets researchers control a camera rig remotely and review captured sessions through a web interface~\cite{ganj2023expar}. CoMIC proposes a multi-site testbed for studying how networking and edge computing affect multi-user XR experiences~\cite{9903382}. We share ExpAR's goal of repeatable AR experiments, but focus on holding an application's inputs fixed while changing its perception model. Our replay provider supplies recorded images and depth through AR Foundation and moves the camera along the recorded path, so we can compare, for example, how two depth estimators change which parts of a virtual object appear behind a real one.

\para{Robotics benchmarks and physical replay.} RoboTurk collects demonstrations by letting people use a smartphone to guide a remote robot arm through tasks such as laying out laundry~\cite{mandlekar2019scaling}. Robomimic compares learning methods on shared human demonstrations of manipulation tasks~\cite{mandlekar2022robomimic}, while SIMPLER tests whether simulation ranks manipulation policies in the same order as trials on real robots~\cite{li2025simpler}. With rosbag2, we can replay recorded sensor messages~\cite{rosbag2}. In our robotics case study (\S\ref{sec:case_arbot}), we use \sysname's sensing, understanding, and action stages to reproduce a participant's movement. We capture camera and inertial signals, estimate the participant's motion, and use ARBot to drive the arm along the recorded path~\cite{Chhajed2026Other}. Our study showcases the usefulness of \sysname for robotic-related study settings.

\para{Capturing scenes, mobility, and interaction.} ScanNet++ pairs mobile color and depth images with laser scans of indoor scenes~\cite{yeshwanth2023scannetpp}. Mobility datasets follow the person carrying the sensors. WeAllWalk labels steps and turns in phone recordings from blind walkers~\cite{flores2016weallwalk}, while MuSoHu records how pedestrians navigate around one another in public spaces~\cite{nguyen2023musohu}. HoloAssist annotates mistakes and instructor interventions during guided tasks~\cite{wang2023holoassist}. ARGUS lets developers inspect how an AR assistant interprets a task by showing headset observations alongside the objects and task steps the assistant detects~\cite{castelo2024argus}. With \sysname, one can build evaluation datasets from their own real-world sessions. We can replay the same camera images and depth maps across models and link each model's output to what the application displayed and what the user did next.  \section{Conclusion}
\label{sec:conclusion}

We built \sysname, an open-source ecosystem for human-centered evaluation of interactive perception systems. We follow an interaction through \emph{sensing}, \emph{understanding}, and \emph{action}, from what a device observes to what a model infers and how an application responds. Our unit of capture and replay is a \emph{spatiotemporal slice}, which preserves timestamped observations, device poses, and the scene and application context for a segment of an interaction. Replaying a slice lets us compare models on the same inputs without asking a person to repeat a movement.

On iOS and Android, the SensorFlex recorder uses hardware encoding to limit capture overhead and writes slices in the open \sfz format. The Unity player replays those inputs in an application, and the Python SDK lets researchers analyze the same recording offline. Our web tools let labs inspect model outputs and share slices, study protocols, and results. We used \sysname to build an XR game to study whether mismatched lighting makes virtual objects easier to spot and to measure how accurately and consistently a robotic arm reproduced recorded human motion. As more labs contribute slices and protocols, we hope researchers can repeat an evaluation on a shared recording and then test whether its findings hold across users, devices, and physical settings.

\bibliographystyle{ACM-Reference-Format}

\appendix

\begin{figure*}[!t]
  \section{Additional Screenshots of Software UI}
  \label{appendix:sec:arbot_dashboard}
\end{figure*}

\begin{figure*}[!t]
  \centering
  \noindent\makebox[\textwidth][c]{\includegraphics[width=1.042\textwidth]{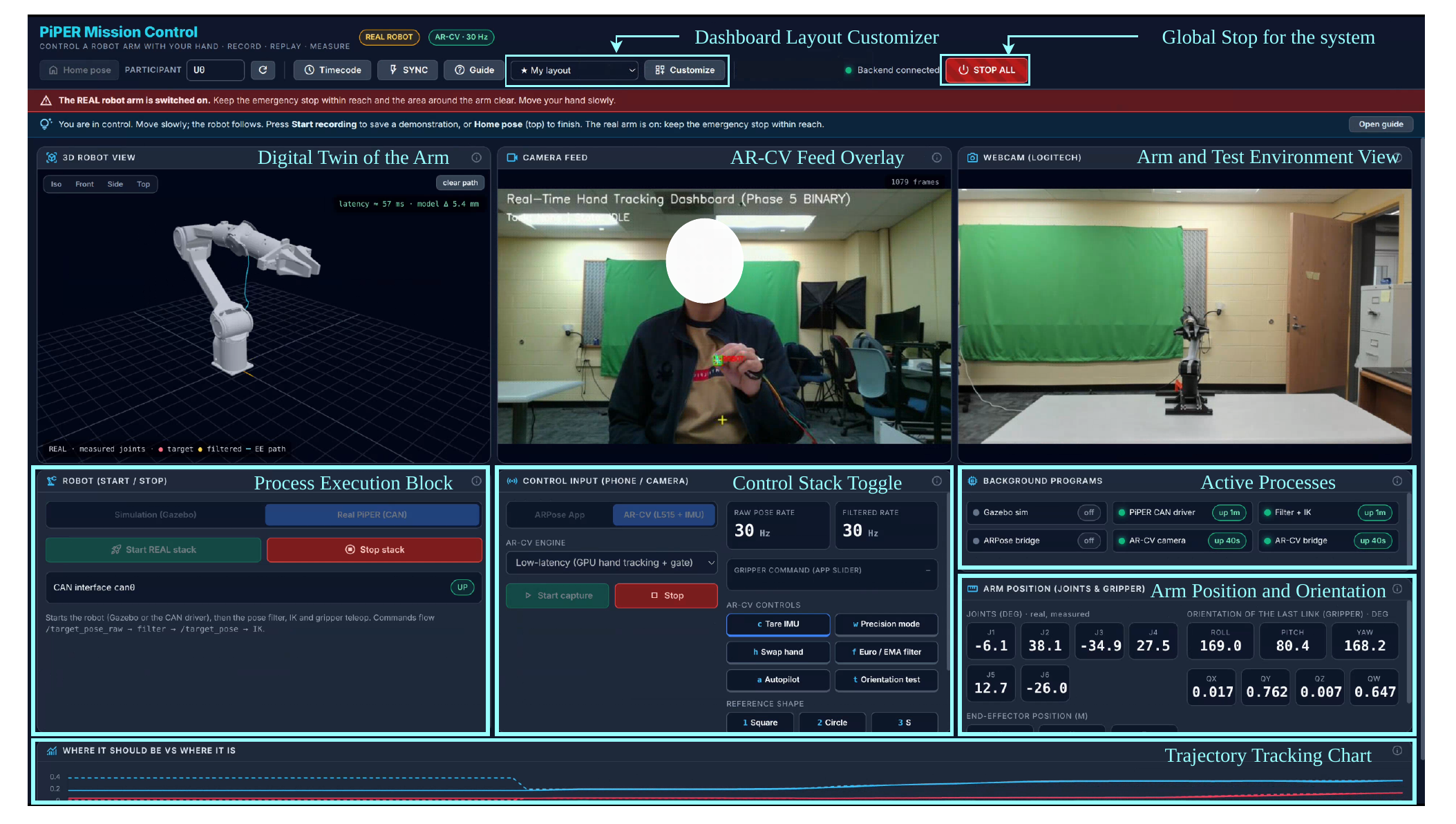}}
    \vspace{-2em}
\caption{The ARBot dashboard during a live session on the real PiPER with the CV+IMU interface (AR-CV in the interface).}
    \vspace{2em}
  \label{fig:case_arbot_dashboard}
  \Description{Annotated screenshot of the ARBot web dashboard. Labeled panels show a 3D model of the robot arm, a camera feed of a participant with a wrist-worn IMU, a webcam view of the robot arm on a table, controls to start the robot in simulation or on the real arm, a toggle between the phone and camera capture interfaces, a list of running programs, joint angles, and a chart of target and actual position.}
\end{figure*}
 \begin{figure*}[!t]
    \centering
    \begin{subfigure}[b]{0.49\linewidth}
        \centering
        \includegraphics[width=\linewidth]{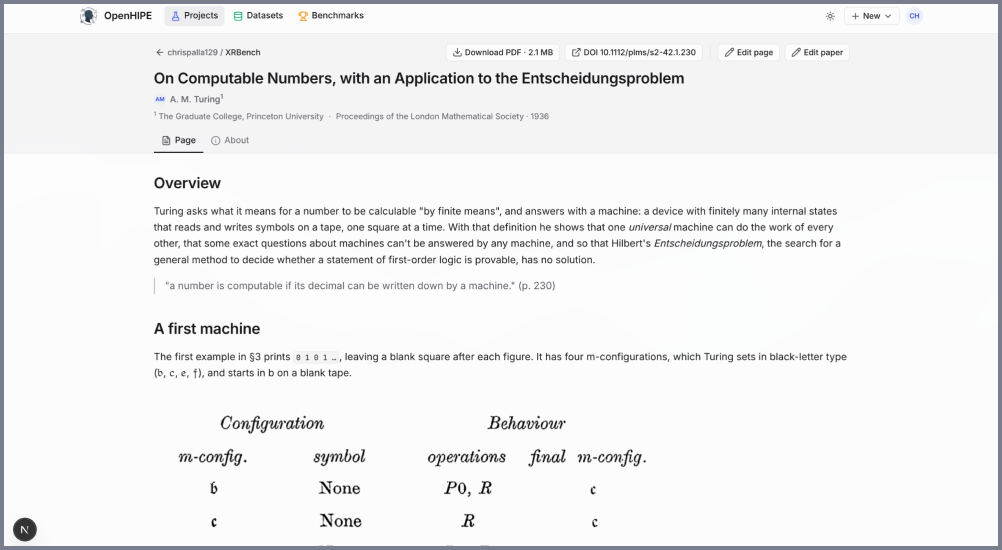}
        \caption{Project Overview}
        \label{subfig:openhipe_web_project}
    \end{subfigure}\hfill
    \begin{subfigure}[b]{0.49\linewidth}
        \centering
        \includegraphics[width=\linewidth]{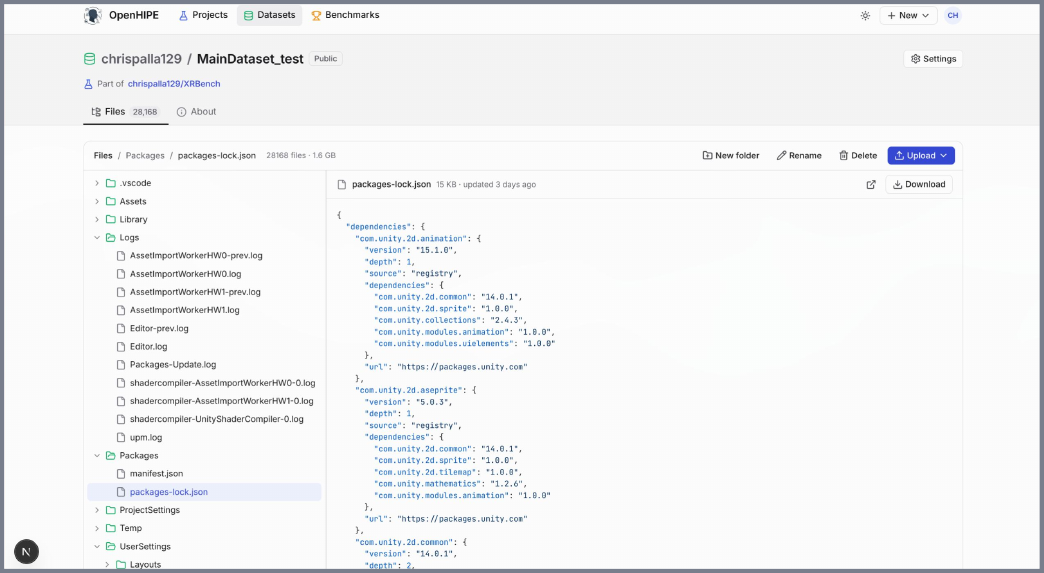}
        \caption{Dataset Page}
        \label{subfig:openhipe_web_dataset}
    \end{subfigure}
    \caption{Screenshots of the OpenHIPE web platform pages. Left: project overview page, Right: dataset page.}
    \label{fig:openhipe_web_ui}
\end{figure*}

\end{document}